# Constraint-Gated Recommendation for Patient-Oriented Health Recommender Systems: A Unified Formal Framework and a Simulation Study

**T. V. Afanasieva**[1]

[1] **Plekhanov Russian University of Economics, Russian Federation, Moscow**; e-mail: afanaseva.tv@rea.ru

**Abstract.** Health recommender systems (HRS) that address patients and lay users directly must produce recommendations that are not only relevant but clinically safe and explainable, often for users with little or no interaction history. The recommender-systems literature offers three formulations of the recommendation task - rating prediction, learning to rank, and semantic search in a knowledge model - but they are usually described with incompatible notation and evaluated with different criteria, which makes it hard to decide how to combine them in a patient-oriented system. This paper makes three contributions. First, we restate the three formulations in a single notation and compare their inputs, objectives, quality criteria, cold-start behaviour and safety guarantees. Second, we propose a constraint-gated hybrid (CG-Hybrid) in which hard clinical constraints from a knowledge base define the admissible candidate set, and a fuzzy knowledge utility and a pairwise learning-to-rank model are fused only inside that set. Third, we evaluate the framework in a fully synthetic simulation of 2,000 patients and 120 lifestyle-recommendation items with five contraindication rules. Across five seeds, CG-Hybrid reached NDCG@5 = $0.884 \pm 0.005$ with no contraindicated items in the top five, against $0.674 \pm 0.009$ and 6.5 % unsafe items for an unconstrained pairwise ranker and $0.603 \pm 0.021$ for a knowledge-only recommender. Using the same knowledge utility as a soft score without the gate still left 7.0 % contraindicated items, so safety came from the gate rather than from the knowledge utility itself. The guarantee held only as far as the knowledge base was complete: removing one rule raised the share of contraindicated items to 1.5 %. The gated hybrid concentrated recommendations in fewer categories than the unconstrained ranker; a simple category quota restored diversity at a cost in NDCG.

## 1. Introduction

Recommender systems were introduced as tools that suggest useful items to users on the basis of their preferences or behaviour [1]. In health care, they have developed into a distinct class of *health recommender systems* (HRS) that support health-related decisions under information overload [15–18]. Reviews consistently distinguish two user groups: health professionals and people who want to manage their own health [17, 18]. This paper concerns the second group. We call a system that produces personalised, evidence-consistent and understandable recommendations for patients and lay users - on diet, physical activity, health literacy, habit and health indicators management, choice of specialist or medical service - a *patient-oriented recommender system* (PORS). A patient-oriented recommendation is a structured text close to a medical report in its sections on monitoring health indicators, health goals and an action plan, but it excludes treatment tactics and drug choice.

Three properties make PORS different from recommenders for e-commerce or media. (i) *Safety.* Some items that a patient might like are contraindicated for that patient: vigorous exercise after a coronary event, high-sodium meals for a person with hypertension. Recommending them is not a ranking error but a potential harm. (ii) *Sparse and biased feedback.* Patients interact with health content rarely, and what they choose reflects preference and habit more than clinical benefit. (iii) *Explainability.* Patients and clinicians need to see why an item was recommended [17, 22].

The recommender-systems literature frames the task in three ways [3, 4]: as *rating prediction*, where a model fills in a sparse user–item rating matrix [2, 5]; as *learning to rank* (LTR), where a model learns to order items from implicit feedback [7–9]; and as *semantic search in a knowledge model*, where items are retrieved and scored by explicit domain knowledge, constraints or cases [10, 12–14]. Systematic reviews show that knowledge-based and hybrid approaches dominate in HRS [18–21, 30], yet published systems rarely state how the formulations are combined, what each component guarantees, and how the combination behaves when the knowledge base is incomplete or the patient has no history.

This paper addresses that gap. Its contributions are:

1. A unified formal statement of the three formulations in one notation, with a comparison of their inputs, objectives, quality criteria, cold-start behaviour and safety properties (Section 3).
2. A constraint-gated hybrid recommender (CG-Hybrid) for PORS. Hard clinical constraints define the admissible set; a fuzzy additive knowledge utility and a content-aware pairwise LTR model are fused only within that set; soft user requirements, but never clinical constraints, may be relaxed (Section 4).
3. A reproducible synthetic simulation that quantifies the trade-offs between relevance, safety, risk-factor coverage, diversity and cold start; an ablation that separates the effect of the safety gate from that of the knowledge utility; an analysis of over-constrained sessions; the sensitivity of the hybrid to the knowledge weight, to how strongly patient behaviour reflects clinical benefit, to noise in expert annotations and to a missing constraint; and a worked example for one patient (Sections 5–6, Appendix).

All data in the experiment are synthetic. The simulation is designed to expose mechanisms - what each component contributes and where the guarantees end - and not to estimate clinical effect. The contraindication rules are illustrative and must not be read as clinical guidance.

## 2. Related work

**Health recommender systems.** Early work defined HRS as recommenders that deliver non-confidential, scientifically proven or generally accepted medical information to a user on the basis of a health profile [15]. Later reviews emphasised the heterogeneity of users, the high stakes of the domain and the need to consider patient values [16], and the scarcity of rigorous evaluation [17, 18, 20, 22]. Collaborative filtering was proposed for tailoring health communication [32], but in HRS it is mostly used inside hybrids. Reviews disagree about whether collaborative or content-based filtering is more common in HRS [18–20], but agree that knowledge-based and hybrid systems prevail, and that evaluation rarely covers safety and user-centred outcomes [20, 22].

**Three formulations.** Rating prediction approximates a sparse rating matrix; matrix factorization (MF) with latent factors became its standard model [5], with variants for implicit feedback [6]. Ratings collected on self-selected items are missing not at random, which biases both training and evaluation [36]. Learning to rank optimises the order of items directly with pointwise, pairwise or listwise losses [8, 9]; Bayesian Personalized Ranking (BPR) is the canonical pairwise method for implicit feedback [7]. Knowledge-based recommenders map explicit user requirements to items through domain knowledge [10]. Constraint-based methods solve a constraint-satisfaction problem and relax constraints when no item satisfies them [12, 14]; case-based methods retrieve items through weighted similarity to stored cases [13]. Burke’s taxonomy of hybrids - weighted, switching, mixed, feature combination, cascade, feature augmentation and meta-level - remains the reference for combining them [11].

**Knowledge and hybrid HRS.** Ontology- and rule-based systems filter unsafe options and generate advice from guidelines, for example for diabetes self-management [23] or healthy-lifestyle challenges [28]. Content-based retrieval has been combined with an ontology to select educational materials for patients with chronic diseases [24]. In cardiovascular prevention, Dogan et al. combined risk prediction, a generative adversarial network that proposes lifestyle changes, and a utility function [25]; our earlier work combined a constraint-based recommender with LSTM risk prediction and an LLM for explanations [26]; Grigoriev et al. built a knowledge-based system for managing risk factors of chronic non-communicable diseases on a heterogeneous semantic network [27]. Large language models are increasingly used across the recommendation pipeline [29], but free generation of medical advice carries a risk of factual errors, which argues for keeping verified knowledge in control of what may be recommended [26, 29].

What is missing is a common formal ground on which these components can be compared, and an evaluation that separates relevance from safety. The present paper provides both for the patient-oriented setting.

## 3. A unified formalization

### 3.1. Notation

Let $\mathcal{U}$ be the set of users (patients) and $\mathcal{I}$ the set of items, $|\mathcal{I}| = m$. A user $u$ is described by a vector of attributes $A_u$ (demographics, clinical indicators, risk factors) and, within a session $t$, by explicit requirements $P_u^t$, which may be hard (e.g. “home exercise only”) or soft (e.g. “prefer short activities”). An item $i$ is described by attributes $A_i$ (category, intensity, composition, targeted risk factors, content features). The interaction history of $u$ is $\Omega_u = \{(u, i, y_{ui})\}$, where $y_{ui}$ is an explicit rating or an implicit signal; it may be empty. A knowledge base $\mathcal{KB}$ contains (a) hard constraints $R_{KB}$ relating $A_u$ and $A_i$ (contraindications), (b) constraints on item attributes $R_i$, and (c) rules that state which items address which risk factors and how strongly. In every formulation the output is an ordered list $\text{Top-}N(u) \subseteq \mathcal{I}$.

### 3.2. Rating prediction

Let $R \in \mathbb{R}^{|\mathcal{U}| \times m}$ be a sparse rating matrix and $\Omega = \{(u, i) : r_{ui} \text{ observed}\}$. The task is to learn $\hat{r}_{ui} = f_\Theta(u, i)$ by

$$\Theta^* = \underset{\Theta}{\operatorname{argmin}} \sum_{(u,i) \in \Omega} \mathcal{L}\left(r_{ui}, f_\Theta(u, i)\right) + \lambda \parallel \Theta \parallel_2^2, \qquad (1)$$

typically with squared loss, and to recommend the $N$ items with the largest $\hat{r}_{ui}$. For MF, $f_\Theta(u, i) = \mu + b_u + b_i + p_u^\top q_i$ with $p_u, q_i \in \mathbb{R}^k$ [5]. Quality is measured by prediction error (RMSE, MAE). The formulation needs a history for every user; a new user has no $p_u$.

### 3.3. Learning to rank

Let $D_u = \{(i, j) : i \succ_u j\}$ be preference pairs derived from $\Omega_u$, e.g. an item the user engaged with ($i$) versus one the user did not ($j$). A scoring function $s_{ui} = g_\theta(u, i)$ is learned with a pairwise loss; for BPR [7]

$$\theta^* = \underset{\theta}{\operatorname{argmin}} \sum_{u \in \mathcal{U}} \sum_{(i,j) \in D_u} -\ln \sigma\left(g_\theta(u, i) - g_\theta(u, j)\right) + \lambda \parallel \theta \parallel_2^2, \qquad (2)$$

where $\sigma$ is the logistic function. Quality is measured by ranking metrics such as NDCG@N [34]. If $g_\theta$ uses content and profile features rather than user identifiers, it can score users without history.

### 3.4. Semantic search in a knowledge model

The admissible candidate set is

$$I_{cand}(u) = \{i \in \mathcal{I} : c(A_u, P_u^t, A_i) = \text{true} \;\; \forall c \in R_{KB} \cup R_i \cup R_u\}, \qquad (3)$$

where $R_u$ are the hard requirements in $P_u^t$. The candidates are ranked by a knowledge utility $f(A_u, P_u^t, A_i, \mathcal{KB})$, for instance a multi-attribute additive utility over the activated rules,

$$s_{ui}^{KB} = \sum_{r \in \mathcal{KB}} w_r \, \mu_r(A_u) \, \beta_{ri}, \qquad i \in I_{cand}(u), \qquad (4)$$

where $\mu_r(A_u) \in [0,1]$ is the degree to which the condition of rule $r$ holds for the patient (a fuzzy membership [33]), $\beta_{ri} \in [0,1]$ is the expert-assessed degree to which item $i$ serves the conclusion of rule $r$, and $w_r \geq 0$ is the importance of the rule. Note that the utility depends on the individual item $i$, not on the candidate set as a whole. If $I_{cand}(u) = \varnothing$, the system relaxes the least important soft requirements and repeats the search [12, 14]. Quality is assessed by user satisfaction, dialogue length and explainability rather than by prediction error.

### 3.5. Comparison

Table 1 summarises the three formulations. The key observation for PORS is that only the knowledge formulation gives a *structural* safety guarantee: an item that violates a constraint in $R_{KB}$ cannot be recommended, whatever the scores are. In the other two formulations safety can be learned only to the extent that unsafe items are rare in the observed behaviour - and patients do choose contraindicated items they like. Conversely, the knowledge formulation does not learn what a particular patient is likely to follow.

**Table 1.** The three formulations of the recommendation task in a common notation.

| | Rating prediction | Learning to rank | Semantic search in a knowledge model |
|---|---|---|---|
| Input | Ratings $r_{ui}$, $(u,i) \in \Omega$ | Interactions $\Omega_u$, pairs $D_u$; optionally $A_u$, $A_i$ | $A_u$, $P_u^t$, $A_i$, $\mathcal{KB}$ |
| Objective | Minimise rating error, Eq. (1) | Minimise ranking loss, Eq. (2) | Satisfy constraints, Eq. (3); maximise utility, Eq. (4) |
| Quality criteria | RMSE, MAE | NDCG@N, MAP@N | Satisfaction, explainability, dialogue length |
| New user | Not solvable without fold-in | Solvable with profile features | Solvable |
| Safety | Learned, not guaranteed | Learned, not guaranteed | Guaranteed for constraints in $R_{KB}$ |
| Explanation | Latent factors, hard to interpret | Feature attributions | Activated rules |
| Main cost | Data volume | Data volume, pair sampling | Building and validating $\mathcal{KB}$ |

### 3.6. Target of a patient-oriented recommendation

For PORS we state the target as constrained maximisation of expected utility:

$$\text{Top-}N(u) = \arg\max_{S \subseteq I_{cand}(u), |S| = N} \sum_{i \in S} \mathrm{E}\left[U_{ui}\right], \qquad U_{ui} = B_{ui} \cdot H_{ui}, \qquad (5)$$

where $B_{ui}$ is the clinical benefit of item $i$ for patient $u$ if the item is followed and $H_{ui} \in [0,1]$ is the probability that $u$ follows it (adherence). The decomposition is a modelling assumption, but it makes the roles of the components explicit: domain knowledge is the natural source of an estimate of $B_{ui}$, observed behaviour is the natural source of an estimate of $H_{ui}$, and the constraint in Eq. (5) is the safety requirement that neither estimate can override.

## 4. The constraint-gated hybrid

Figure 1 shows the proposed architecture. In Burke’s terms [11] it is a cascade (a knowledge gate followed by ranking) combined with a weighted hybrid inside the gate.

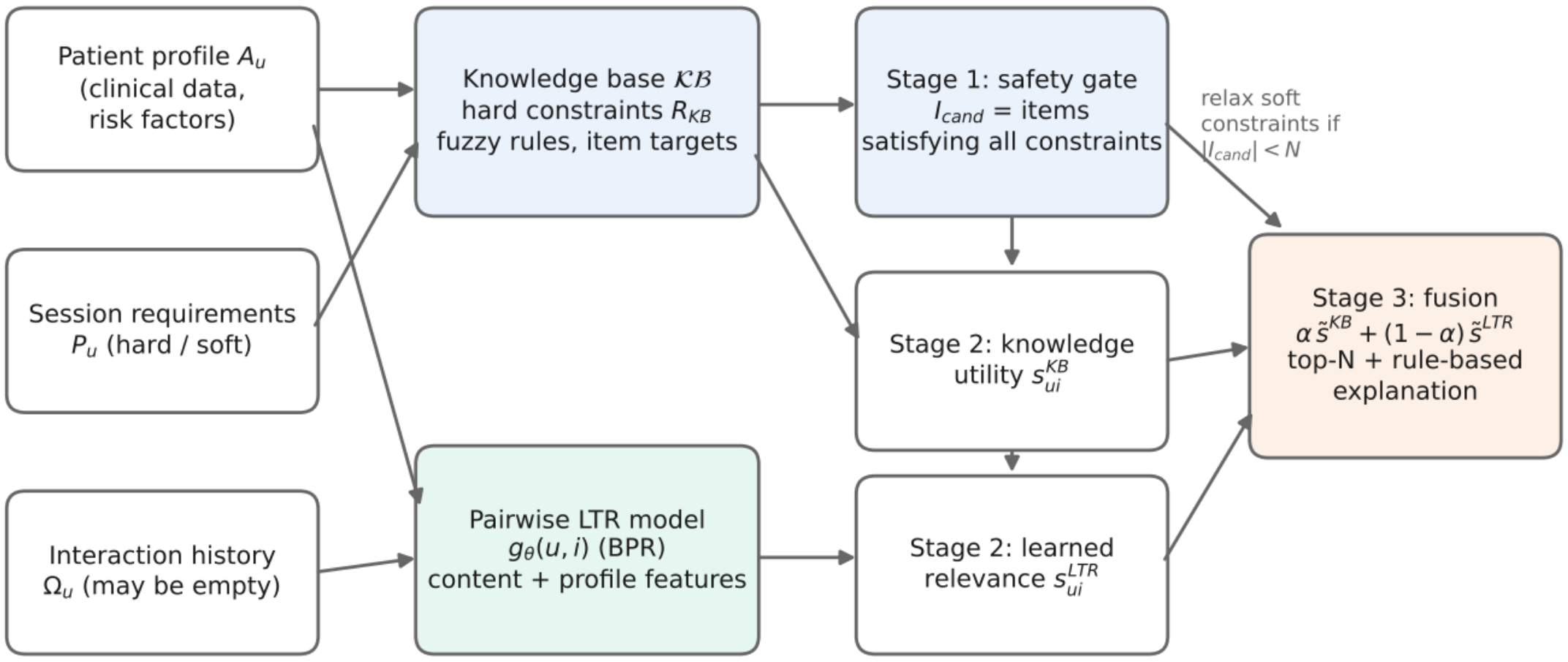

**Figure 1.** Architecture of the constraint-gated hybrid recommender (CG-Hybrid).

**Stage 1: safety gate.** The candidate set $I_{cand}(u)$ is computed by Eq. (3). If $|I_{cand}(u)| < N$, soft session requirements are relaxed in order of increasing importance. Clinical constraints $R_{KB}$ are never relaxed; if the set is still too small, the list is completed with a referral item (e.g. “discuss with your doctor”). The gate costs $O(|R_{KB}| \cdot m)$ per user.

**Stage 2a: knowledge utility.** $s_{ui}^{KB}$ is computed by Eq. (4) with one rule per risk factor $f$: $\mu_f(A_u)$ is a piecewise-linear membership of the patient’s risk level (e.g. systolic blood pressure from 130 to 160 mm Hg), $\beta_{fi}$ is the expert assessment of how strongly item $i$ addresses $f$, and $w_f$ is the clinical importance of $f$. This estimates $B_{ui}$ in Eq. (5).

**Stage 2b: learned relevance.** $s_{ui}^{LTR} = \theta^\top \phi(u, i)$ is a pairwise ranker trained by Eq. (2). The feature map

$$\phi(u, i) = [\, x_u \otimes x_i \,;\; p_u \otimes c_i \,], \qquad p_u = \frac{1}{|\Omega_u^+|} \sum_{j \in \Omega_u^+} c_j \,, \qquad (6)$$

crosses the standardised patient attributes $x_u$ with the item attributes $x_i$, and a content-based preference profile $p_u$ - the mean content vector $c_j$ of the items the patient engaged with - with the item content vector $c_i$. For a patient without history $p_u = 0$ and the score relies on $x_u \otimes x_i$ only. This estimates $H_{ui}$.

**Stage 3: fusion and explanation.** Within $I_{cand}(u)$ both scores are standardised to zero mean and unit variance ($\tilde{s}$) and combined:

$$s_{ui} = \alpha_u \, \tilde{s}_{ui}^{KB} + (1 - \alpha_u) \, \tilde{s}_{ui}^{LTR}, \qquad \alpha_u = \alpha_{\min} + (1 - \alpha_{\min}) \frac{n_0}{n_0 + |\Omega_u|}. \qquad (7)$$

With $n_0 = 0$ the weight is constant; with $n_0 > 0$ the knowledge component dominates for patients with a short history, which is a switching-style hybrid [11]. $\alpha_{\min}$ and $n_0$ are tuned on validation data. Each recommended item carries the rules that admitted it and the risk factors it addresses, which can be rendered as a template or passed to an LLM to produce a plain-language explanation [26]; the LLM does not change the list.

The procedure for one patient is:

1. Compute $I_{cand}(u)$ by Eq. (3); relax soft requirements if $|I_{cand}(u)| < N$.
2. Compute $s_{ui}^{KB}$ by Eq. (4) and $s_{ui}^{LTR}$ by Eq. (6) for $i \in I_{cand}(u)$.

3. Standardise both within $I_{cand}(u)$, fuse by Eq. (7), take the top $N$.
4. Attach the activated rules to each item and generate the explanation.

**Property.** If $R_{KB}$ contains every contraindication that applies to the patient, no recommended item is contraindicated, for any $\alpha_u$ and any learned model. The guarantee is exactly as strong as the knowledge base: a contraindication missing from $R_{KB}$ is protected only by whatever the learned model happens to have learned. Section 6 measures this, and also shows that the knowledge utility without the gate does not provide the guarantee (Section 6.4).

# 5. Simulation study

## 5.1. Why a simulation

Evaluating safety requires knowing, for every patient–item pair, whether the item is contraindicated and what its true utility is. Observational HRS data do not contain this for items the patient never tried. A simulation provides a complete ground truth, at the price of external validity. All patients, items, rules and feedback below are generated by code; no real patient data are used.

## 5.2. Data generator

**Patients.** We generate 2,000 patients with age $\sim U(30,75)$, sex, systolic blood pressure (SBP), total cholesterol (TC), body-mass index (BMI), smoking, diabetes, low physical activity, joint disease and coronary heart disease (CHD), with plausible dependences on age and BMI. Six risk factors are considered: hypertension, hypercholesterolaemia, excess weight, smoking, diabetes and low physical activity. The *true* severity of each continuous factor is a logistic function (e.g. $\sigma\big((\mathrm{SBP}-140)/8\big)$), whereas the knowledge base uses a different, piecewise-linear membership (e.g. $\min\big(1,\max(0,(\mathrm{SBP}-130)/30)\big)$), so that expert knowledge is approximate. Each patient also has a latent preference vector $z_u \in \mathbb{R}^4$ that the system never observes; its first component, appetite for intensive activity, decreases with age. The share of patients with an active factor (severity above 0.5) is 28.5 % for hypertension, 62.3 % for hypercholesterolaemia, 50.9 % for excess weight, 27.4 % for smoking, 5.7 % for diabetes and 44.3 % for low activity (means over five seeds).

**Items.** The catalogue has 120 items: 40 diet items, 40 physical-activity items, 20 educational materials, 10 habit-management items and 10 referrals. Each item has a content vector $c_i \in \mathbb{R}^4$, a popularity term, flags (intensity: low, moderate or vigorous; high-impact; high sodium; high sugar; fasting protocol) and a true target vector $b_i \in [0,1]^6$ giving how strongly it addresses each risk factor. The knowledge base receives an expert annotation $\beta_i$ of $b_i$, perturbed by Gaussian noise ($\sigma_{KB} = 0.15$) and rounded to quarters. Vigorous, high-sodium, high-sugar and fasting items are made more attractive, so that what patients like and what is safe for them partly conflict.

**Constraints.** Five illustrative contraindication rules form $R_{KB}$ (Table 2). They mimic the kind of restrictions found in prevention guidelines [31] but are simplified and were not derived from them. Together they exclude at least one item for 48.5 % of patients and exclude 4.4 % of all patient–item pairs.

**Table 2.** Illustrative contraindication rules (not clinical guidance) and the share of patients for whom each rule excludes at least one item.

| Rule | Item condition | Patient condition | Patients affected |
| --- | --- | --- | --- |
| C1 | Vigorous physical activity | CHD, or SBP ≥ 180 mm Hg, or age ≥ 70 | 16.8 % |
| C2 | High-impact physical activity | Joint disease, or BMI ≥ 35 | 16.1 % |
| C3 | High-sugar diet item | Diabetes | 5.7 % |
| C4 | High-sodium diet item | SBP ≥ 140 mm Hg | 28.5 % |
| C5 | Fasting protocol | Diabetes | 5.7 % |

**Ground truth.** The true clinical benefit is $B_{ui} = \sum_f \mathrm{sev}_{uf}\, b_{if} + 0.05$, adherence is $H_{ui} = \sigma(z_u^\top c_i + \pi_i - 0.5)$ with item popularity $\pi_i$, and the true utility is $U_{ui} = B_{ui}H_{ui}$ for admissible items. A contraindicated item has zero gain.

**Behaviour.** Each patient has a history of $\min(40{,}5 + \mathrm{Poisson}(15))$ items (20.0 on average), sampled without replacement with probabilities proportional to $\exp(1.5\, a_{ui} + \beta B_{ui})$, where $a_{ui} = z_u^\top c_i + \pi_i$ is the affinity and $\beta = 1$ controls how much behaviour reflects clinical benefit. Contraindicated items are chosen with a reduced probability (factor 0.6) but are not avoided: they make up 5.1 % of observed interactions. Explicit ratings on the chosen items are $\mathrm{clip}(\mathrm{round}(3 + a_{ui} + B_{ui} + \varepsilon), 1{,}5)$, $\varepsilon \sim N(0, 0.7^2)$.

## 5.3. Compared methods

- **POP** - items ranked by the number of interactions of training patients.
- **MF-RP** - rating prediction with biased MF [5] ($k = 8$, SGD, 30 epochs, learning rate 0.01, $\lambda = 0.05$); test patients are folded in by ridge regression on their ratings with item factors fixed; without ratings the ranking falls back to item biases. As a sanity check, on held-out ratings MF reached RMSE 0.746 against 0.780 for item biases and 0.824 for the global mean.
- **BPR-LTR** - the pairwise ranker of Eq. (6) trained with BPR [7] (Adam [35], 40 epochs, batch 512, learning rate 0.05 with decay 0.95, $\lambda = 10^{-3}$, one sampled negative per positive).
- **KB** - the safety gate and the knowledge utility of Eq. (4) alone.
- **LTR+Filter** - BPR-LTR restricted to $I_{cand}(u)$ (a cascade without the knowledge utility).
- **CG-Hybrid** - the proposed method, Eq. (7).
- **CG-Hybrid, incomplete KB** - the same, but with rule C2 missing from $R_{KB}$ (the knowledge utility is unchanged).
- **Hybrid without gate** - the fusion of Eq. (7) over all items, with no candidate filtering; the knowledge utility acts only as a soft score. Its weight $\alpha$ was tuned separately on validation patients (selected 0.5 in three seeds and 0.4 in two).
- **CG-Hybrid + quota** - CG-Hybrid followed by a re-ranking that admits at most two items from one category into the top five.

## 5.4. Protocol and metrics

Patients are split into 1,400 for training, 200 for validation and 400 for testing. Learned models are trained on the histories of training patients only. The hybrid parameters were chosen on validation patients by grid search over $\alpha_{\min} \in \{0{,}0.1, \ldots, 0.6{,}0.8\}$ and $n_0 \in \{0,1,2,5,10\}$, averaging NDCG@5 over history lengths $h \in \{0,1,2,5,10,20\}$. In the main (“warm”) evaluation each test patient’s full history is used; in the cold-start evaluation only the first $h$ interactions are revealed. All items are ranked, since repeating a lifestyle recommendation the patient already follows is legitimate.

The metrics are: **NDCG@5** and **NDCG@10** [34] with gain $U_{ui}$ for admissible items and 0 for contraindicated ones; **Unsafe@5**, the share of contraindicated items in the top five; **Unsafe patients**, the share of patients with at least one contraindication who receive at least one contraindicated item in the top five; and **RF coverage@5**, the share of a patient’s active risk factors addressed ($b_{if} \geq 0.5$) by at least one of the top five items. We also report **Categories@5**, the number of distinct item categories among the top five (1 to 5). Results are means ± standard deviations over five seeds; each seed regenerates the population, the catalogue and the feedback. For pairwise comparisons with CG-Hybrid we pool the 2,000 test patients of the five seeds and apply the two-sided Wilcoxon signed-rank test to per-patient NDCG@5; 95 % confidence intervals for NDCG@5 are obtained by a patient-level bootstrap with 2,000 resamples.

# 6. Results

## 6.1. Warm patients

Table 3 gives the results for test patients with full histories. CG-Hybrid achieved the highest NDCG@5 (0.884 ± 0.005) and the highest risk-factor coverage (0.895), with no contraindicated items. The unconstrained ranker BPR-LTR was the best single learned model (0.674) but placed contraindicated items in 6.5 % of top-five positions and reached 41.7 % of patients with contraindications. Filtering its output through the safety gate removed the unsafe items and *raised* NDCG@5 to 0.723, because the removed items have zero gain. The knowledge recommender was safe and covered risk factors well (0.850), but at 0.603 ranked lower than the filtered learner, since it ignores what patients are likely to follow.

Rating prediction ranked worst (0.419), below popularity, although its rating error was lower than that of the baselines (Section 5.3). This is the selection-bias effect described by Marlin and Zemel [36]: ratings exist only for items patients chose, so a model that fits them well does not learn how useful unseen items are.

**Table 3.** Warm patients (full history, 20 interactions on average). Mean ± SD over five seeds; 400 test patients per seed.

| Method | NDCG@5 | NDCG@10 | Unsafe@5, % | Unsafe patients, % | RF coverage@5 |
|---|---|---|---|---|---|
| POP | 0.491 ± 0.014 | 0.518 ± 0.020 | 18.4 ± 4.4 | 94.1 ± 7.2 | 0.855 ± 0.045 |
| MF-RP | 0.419 ± 0.010 | 0.461 ± 0.011 | 12.5 ± 1.6 | 70.8 ± 4.1 | 0.818 ± 0.031 |
| BPR-LTR | 0.674 ± 0.009 | 0.706 ± 0.008 | 6.5 ± 0.9 | 41.7 ± 3.4 | 0.762 ± 0.034 |
| KB | 0.603 ± 0.021 | 0.642 ± 0.016 | 0 | 0 | 0.850 ± 0.021 |
| LTR+Filter | 0.723 ± 0.010 | 0.752 ± 0.009 | 0 | 0 | 0.760 ± 0.035 |
| **CG-Hybrid** | **0.884 ± 0.005** | **0.891 ± 0.003** | **0** | **0** | **0.895 ± 0.013** |
| CG-Hybrid, KB without C2 | 0.871 ± 0.007 | 0.878 ± 0.005 | 1.5 ± 0.5 | 10.0 ± 1.6 | 0.893 ± 0.013 |

## 6.2. Cold start

Figure 2 shows NDCG@5 as a function of the number of revealed interactions. With no history, the knowledge recommender (0.603) outperformed both learned rankers (0.486 for BPR-LTR, 0.533 after filtering), and CG-Hybrid was only slightly better than KB (0.616). A single interaction raised CG-Hybrid to 0.766, and it remained the best method at every history length, reaching 0.883 at $h = 20$. The filtered learner overtook the knowledge recommender at two interactions, and the unfiltered one only between two and five.

Contrary to our expectation, the adaptive weighting in Eq. (7) brought no gain: the grid search selected $n_0 = 0$ and $\alpha = 0.5$ in all five seeds, so the reported CG-Hybrid uses a constant weight. A likely reason is that the learned component already handles patients without history through profile features ($x_u \otimes x_i$), so it does not need to be switched off for them.

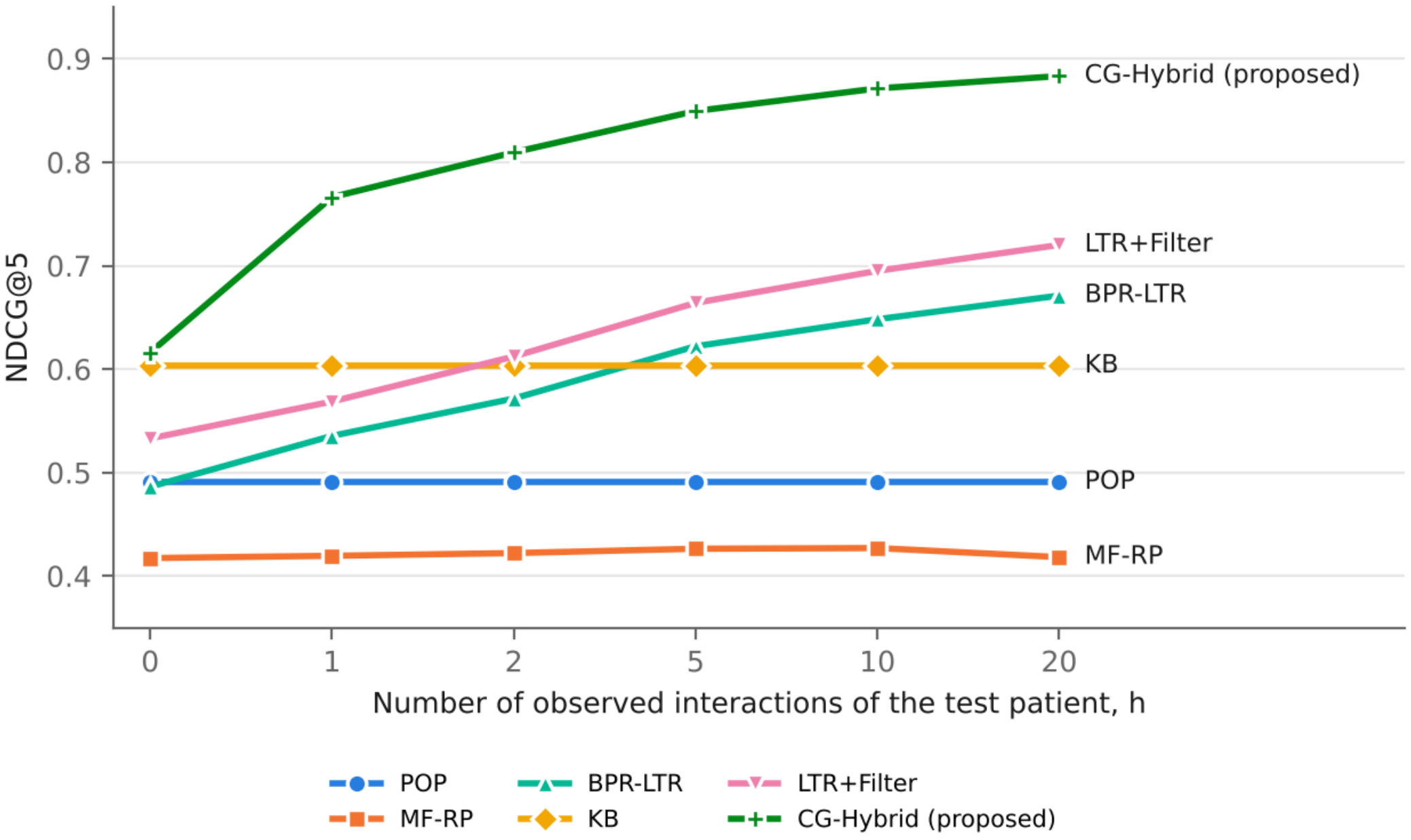

**Figure 2.** NDCG@5 versus the number of revealed interactions $h$ of the test patient (mean over five seeds).

## 6.3. Sensitivity

**Knowledge weight.** On validation data NDCG@5 rose from 0.632 at $\alpha = 0$ (learned score only, inside the gate) to 0.799 at $\alpha = 0.5$ and fell to 0.715 at $\alpha = 0.8$ (Figure 3a). Both components are needed, and the optimum is broad.

**How much behaviour reflects benefit.** We varied $\beta$, the weight of clinical benefit in patients’ choices (three seeds per value; Figure 3b). When choices ignore benefit ($\beta = 0$), the learned rankers performed at the level of the knowledge recommender (0.572 and 0.601 against 0.598), and the hybrid gained most (0.866). When choices strongly reflect benefit ($\beta = 4$), the filtered learner approached the hybrid (0.883 against 0.892) and the selected knowledge weight fell to $\alpha = 0.3$. The knowledge component therefore matters most where patient behaviour is a poor guide to clinical benefit - arguably the typical case in prevention.

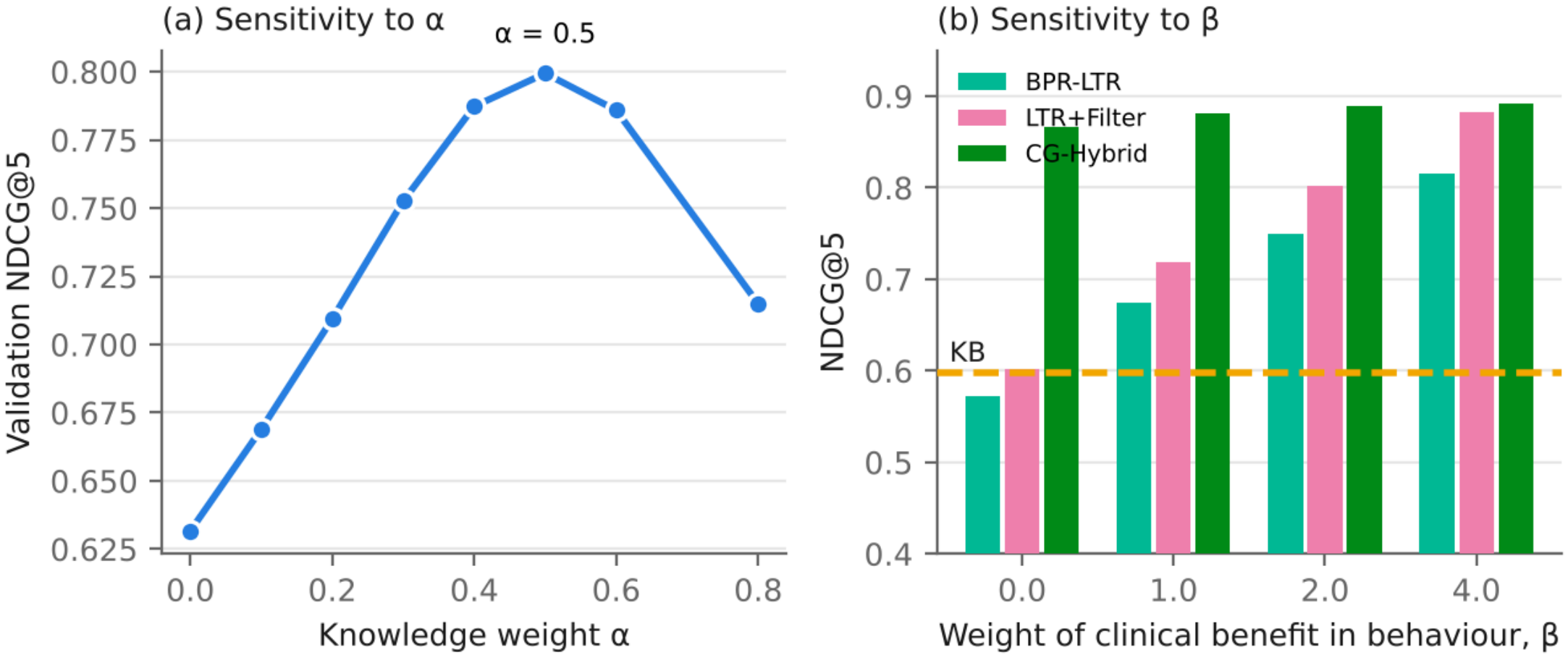

**Figure 3.** (a) Validation NDCG@5 versus the knowledge weight $\alpha$ (constant weight, five seeds). (b) Test NDCG@5 versus the weight $\beta$ of clinical benefit in simulated behaviour (three seeds); the dashed line is the knowledge-only recommender.

**Noise in expert annotations.** Table 4 shows the effect of noisier item annotations $\beta_i$. The knowledge recommender lost 0.052 NDCG@5 when the noise grew from 0.15 to 0.5, and the hybrid lost 0.058, but the hybrid stayed well above the filtered learner (0.824 against 0.711). Safety is not affected by this noise, because the constraints use item flags, not annotations.

**Table 4.** NDCG@5 for warm patients under increasing noise $\sigma_{KB}$ in expert annotations of item targets (mean ± SD, three seeds).

| $\sigma_{KB}$ | KB | LTR+Filter | CG-Hybrid |
|---|---|---|---|
| 0.15 | 0.598 ± 0.016 | 0.718 ± 0.010 | 0.882 ± 0.005 |
| 0.30 | 0.564 ± 0.020 | 0.714 ± 0.012 | 0.847 ± 0.011 |
| 0.50 | 0.546 ± 0.024 | 0.711 ± 0.012 | 0.824 ± 0.017 |

**Incomplete knowledge base.** Removing rule C2 (Table 3, last row) changed NDCG@5 little (0.871) but let contraindicated items into 1.5 % of top-five positions and reached 10.0 % of patients with contraindications. Neither the knowledge utility nor the learned score kept these items out of the top five, which confirms that the safety guarantee is exactly as strong as the knowledge base.

## 6.4. Is the gate necessary?

Table 5 separates the effect of the safety gate from that of the knowledge utility. Fusing the same two scores over all items, without filtering, gave NDCG@5 = 0.827 but put contraindicated items into 7.0 % of top-five positions - slightly more than the unconstrained ranker - and reached 40.8 ± 4.9 % of patients with contraindications. The knowledge utility rewards items that address a patient’s risk factors, and some of the items that address them best (vigorous activity for low activity and excess weight, for instance) are exactly the contraindicated ones. Knowledge used only as a score therefore does not make recommendations safe; the gate does. CG-Hybrid was better than every other method on per-patient NDCG@5 (Wilcoxon signed-rank test, $p < 10^{-50}$ for every comparison; Table 5).

**Table 5.** Gate ablation, diversity and statistical comparison (warm patients). NDCG@5: mean ± SD over five seeds and patient-level bootstrap 95 % CI; Δ: mean per-patient difference CG-Hybrid minus method; p: two-sided Wilcoxon signed-rank test on 2,000 pooled patients.

| Method | NDCG@5 | 95 % CI | Δ vs CG-Hybrid | p | Unsafe@5, % | Categories@5 |
|---|---|---|---|---|---|---|
| POP | 0.491 ± 0.014 | 0.482–0.499 | +0.393 | $< 10^{-300}$ | 18.4 ± 4.4 | 2.00 ± 0.00 |
| MF-RP | 0.419 ± 0.010 | 0.410–0.428 | +0.465 | $< 10^{-300}$ | 12.5 ± 1.6 | 2.31 ± 0.13 |
| BPR-LTR | 0.674 ± 0.009 | 0.665–0.683 | +0.210 | $3 \times 10^{-273}$ | 6.5 ± 0.9 | 2.03 ± 0.07 |
| KB | 0.603 ± 0.021 | 0.596–0.611 | +0.281 | $< 10^{-300}$ | 0 | 1.25 ± 0.08 |
| LTR+Filter | 0.723 ± 0.010 | 0.714–0.731 | +0.161 | $4 \times 10^{-239}$ | 0 | 2.05 ± 0.07 |
| Hybrid without gate | 0.827 ± 0.013 | 0.819–0.834 | +0.057 | $6 \times 10^{-54}$ | 7.0 ± 1.0 | 1.60 ± 0.08 |
| **CG-Hybrid** | **0.884 ± 0.005** | **0.880–0.887** | - | - | **0** | 1.56 ± 0.04 |
| CG-Hybrid + quota | 0.771 ± 0.010 | 0.767–0.775 | +0.113 | $5 \times 10^{-267}$ | 0 | 3.05 ± 0.02 |

## 6.5. Diversity

The gated hybrid concentrated its lists: on average its top five covered 1.56 categories, against 2.03 for the unconstrained ranker and 1.25 for the knowledge recommender (Table 5). Diet items, which address several risk factors at once, dominated. A patient-oriented recommendation is usually expected to cover several areas - diet, activity, education, habits - so this is a real weakness. Allowing at most two items per category raised coverage to 3.05 categories at a cost of 0.113 in NDCG@5; the result (0.771) still exceeded every non-hybrid method. NDCG as defined here does not reward diversity, so the cost is partly an artefact of the metric; how to value breadth of advice against expected benefit is a clinical decision that the framework leaves to the designer.

### 6.6. Over-constrained sessions

To test the relaxation step we gave every test patient a session request for physical-activity recommendations (R1) and, each with probability 0.7, three further hard requirements: at least moderate intensity (R2), home-based (R3) and no equipment (R4), in a random order of importance. Clinical constraints were applied first in all policies. The request was over-constrained - fewer than five admissible items - in 252 of 2,000 sessions (12.6 %; from 0.3 % to 40 % depending on the generated catalogue). We compared three policies on these sessions (Table 6): no relaxation; relaxation of patient requirements in increasing order of importance, as in CG-Hybrid; and relaxation of the requirement whose removal admits the most items, a common heuristic that ignores stated importance. Clinical constraints were never relaxed, and no policy recommended a contraindicated item. Without relaxation the lists were on average only 68 % full. Both relaxation policies filled the lists by dropping about one requirement, but the gain-based heuristic dropped the patient’s most important requirement in 29 % of sessions, whereas importance-ordered relaxation always kept it.

**Table 6.** Over-constrained sessions (252 sessions pooled over five seeds).

| Policy | List filled, % | Requirements relaxed | Requirements met by recommended items, % | Most important requirement kept, % | Unsafe@5, % |
| --- | --- | --- | --- | --- | --- |
| No relaxation | 68.1 | 0 | 100 | 100 | 0 |
| Relax by importance (CG-Hybrid) | 100 | 1.04 | 85.6 | 100 | 0 |
| Relax by maximal gain | 100 | 1.00 | 83.6 | 71.4 | 0 |

### 6.7. A worked example

To show what the pipeline does for one person, we took a test patient from seed 0 with several contraindications: age 69, SBP 166 mm Hg, total cholesterol 3.9 mmol/L, BMI 25.2, diabetes, joint disease and coronary heart disease, 22 past interactions. Ten of those interactions were with items that are contraindicated for this patient - fasting protocols, high-sodium and high-sugar menus, vigorous activities - which is exactly the behaviour a learned model imitates. The knowledge base assigned full membership to hypertension and diabetes and near zero to the other risk factors.

The safety gate excluded 39 of the 120 items: all 11 vigorous activities (rule C1, coronary heart disease), 11 high-impact activities (C2, joint disease; some overlap with C1), 9 high-sugar menus (C3), 9 high-sodium menus (C4) and 7 fasting protocols (C5). The unconstrained ranker’s top five contained two of them - a fasting low-glycaemic menu (C5) and a high-sodium calorie-controlled menu (C4) - and reached NDCG@5 = 0.55 for this patient. CG-Hybrid returned the list in Table 7 (NDCG@5 = 0.93).

**Table 7.** CG-Hybrid recommendations for the example patient ($\alpha = 0.5$). $\tilde{s}^{KB}$ and $\tilde{s}^{LTR}$ are the standardised component scores, $s$ the fused score; the last column lists the risk factors with the largest contribution to $s^{KB}$.

| Rank | Item | $\tilde{s}^{KB}$ | $\tilde{s}^{LTR}$ | $s$ | Addresses |
| --- | --- | --- | --- | --- | --- |
| 1 | DASH-style meal plan | 1.97 | 2.34 | 2.15 | Hypertension, diabetes |
| 2 | Low-glycaemic menu | 1.22 | 2.60 | 1.91 | Diabetes, hypertension |
| 3 | DASH-style meal plan (second variant) | 1.33 | 2.35 | 1.84 | Hypertension, diabetes |
| 4 | Calorie-controlled menu | 2.47 | 1.07 | 1.77 | Hypertension, diabetes |
| 5 | Low-intensity outdoor activity, no equipment | 1.83 | 0.59 | 1.21 | Diabetes, hypertension |

The fusion is visible in the table: item 2 is ranked high mainly because the patient is likely to follow it, item 4 mainly because it addresses the patient’s risk factors, and item 5 enters the list with only a modest learned score because it is one of the few admissible activities that serve both risk factors. From the activated rules, the explanation for the first item can be generated as follows (template output; an LLM may rephrase it but not change its content):

> *DASH-style meal plan.* Recommended because your blood pressure (166 mm Hg) is above the target level and you have diabetes; this plan is designed to lower blood pressure and is suitable for people with diabetes. It was checked against your health conditions: 39 options were excluded for you, including vigorous and high-impact exercise (coronary heart disease, joint problems), high-sugar and fasting diets (diabetes) and salty meals (high blood pressure).

The list also illustrates the diversity issue of Section 6.5: four of the five items are menus.

### 6.8. Computational cost

On a single CPU core with unoptimised Python and NumPy, training the pairwise ranker (247 parameters, about 28,000 training interactions) took $8.0 \pm 0.3$ s and training MF took $18.3 \pm 0.6$ s. Producing a recommendation for one patient - the safety gate, both scores and the fusion over 120 items - took $0.40 \pm 0.06$ ms. The online cost grows linearly with the number of rules and items.

## 7. Discussion

**Safety must be structural.** In the simulation, a ranker trained on realistic behaviour recommended contraindicated items to four in ten patients who had contraindications, even though such choices were less frequent in its training data. Learned models reproduce what patients do, and patients do choose items that are unsafe for them. Adding the knowledge utility as a score did not fix this (Section 6.4). A hard gate built from clinical knowledge removes the problem by construction and, because contraindicated items have no value, costs nothing in relevance. For PORS this argues for treating clinical constraints as a separate layer that no score can override, rather than as one more feature.

**The components estimate different things.** The large gain of the hybrid over each component follows from the utility decomposition in Eq. (5): the knowledge base estimates clinical benefit, behaviour estimates adherence, and their product is what matters. We built the simulator on this assumption, so the size of the gain partly reflects the design; the sensitivity analysis shows how the gain shrinks as behaviour comes to reflect benefit. Whether the decomposition holds in real patient populations is an empirical question that this study cannot answer.

**Relevance is not the whole objective.** The gated hybrid produced narrow lists, mostly menus, because diet items address several risk factors at once. A category quota fixed this at a measurable cost in NDCG. Since NDCG ignores the value of covering several areas of lifestyle, the right balance should be set together with clinicians, for example as a minimum number of categories per recommendation.

**Rating prediction is a poor fit.** Patients rate only what they chose. A model that predicts those ratings accurately can still rank unseen items badly, as MF did here. For PORS, ranking from implicit feedback, combined with knowledge, is the more appropriate learned component.

**Where the knowledge base is weak.** The guarantee ends where the knowledge base ends, and annotation noise lowers the quality of the knowledge utility. Building, validating and maintaining the knowledge base therefore remains the critical and most expensive part of a PORS. LLMs can help extract candidate rules from guidelines and explain recommendations in plain language [26, 29], but in the proposed architecture they stay outside the safety gate.

**Limitations.** (i) All data are synthetic; patient attributes, risk factors, item effects and behaviour follow simplified assumptions, and the five rules are illustrative, not derived from clinical guidelines. (ii) Recommendations are evaluated for one session; habit formation, changes in risk factors over time and the effect of explanations on adherence are not modelled. (iii) The learned component is a linear pairwise model; deeper models may narrow the gap between LTR+Filter and the hybrid. (iv) Explanations were generated from templates and were not evaluated with patients or clinicians. (v) The relaxation scenario uses four simple requirements on one category, and the over-constrained rate depended strongly on the generated catalogue. (vi) The selection of $\alpha$ used simulated ground truth on validation patients, which is not available in practice; there it would be tuned on observed outcomes or set by experts.

**Next steps.** We plan to validate the framework on anonymised data from a deployed digital-prevention recommender that combines fuzzy health-indicator models, machine-learning classifiers, SCORE risk scales and generative models over production rules, replacing the simulated ground truth with observed adherence and changes in risk factors.

## 8. Conclusion

We restated the three formulations of the recommendation task in one notation and showed that only the knowledge formulation offers a structural safety guarantee, while only the learned formulations capture what a patient is likely to follow. A constraint-gated hybrid - hard clinical constraints first, then a fused knowledge utility and pairwise ranker inside the admissible set - combined both properties in a synthetic simulation: it ranked best at every history length and recommended no contraindicated items, as long as the knowledge base contained the relevant constraint. The same knowledge used only as a soft score did not prevent contraindicated recommendations, so the gate, not the knowledge utility, is what makes the system safe. The price of the hybrid’s focus on clinical benefit was narrower lists, which a category quota can widen. The study is a controlled demonstration of mechanisms; its quantitative results should not be read as estimates of clinical effectiveness.

**Disclaimer.** The rules and items in this paper are illustrative and are not medical advice.

**Funding**: The study was supported by the Russian Science Foundation grant No. 25-21-20116, https://rscf.ru/project/2521-20116.

**Data and code availability.** The simulator, experiment, analysis and figure scripts (Python, NumPy, SciPy, Matplotlib) are available from the authors on request. Appendix A lists all parameters.

**Conflicts of Interest**: The authors declare no conflict of interest.

## Appendix A. Simulation and training parameters

**Table A1.** Parameters of the data generator, the models and the evaluation.

| Group | Parameter | Value |
| --- | --- | --- |
| Population | Patients (train / validation / test) | 2,000 (1,400 / 200 / 400) |
| | Age | $U(30,75)$ years |
| | SBP | $N(128 + 0.4(\text{age} - 50), 18^2)$, clipped to 95–205 mm Hg |
| | Total cholesterol | $N(5.3, 1.0^2)$, clipped to 3–9 mmol/L |
| | BMI | $N(27, 4.5^2)$, clipped to 17–45 $kg/m^2$ |
| | Smoking, diabetes, low activity, joint disease, CHD | Bernoulli; logistic in age, BMI, smoking and SBP (see code) |
| | True severity of continuous factors | $\sigma\big((\text{SBP} - 140)/8\big)$, $\sigma\big((\text{TC} - 5.0)/0.5\big)$, $\sigma\big((\text{BMI} - 27)/2.5\big)$ |
| | Knowledge-base membership | $\text{clip}\big((\text{SBP} - 130)/30\big)$, $\text{clip}\big((\text{TC} - 4.5)/2\big)$, $\text{clip}\big((\text{BMI} - 25)/10\big)$ to [0, 1] |
| | Latent preference $z_u$ | $N(0, I_4)$; first component minus $0.02(\text{age} - 50)$ |
| Catalogue | Items by category | Diet 40, activity 40, education 20, habit 10, referral 10 |
| | Activity intensity (low / moderate / vigorous) | 0.35 / 0.40 / 0.25 |
| | High-impact share | 0.5 of vigorous, 0.15 of moderate activities |

| Group | Parameter | Value |
| --- | --- | --- |
| | High-sodium / high-sugar / fasting share | 0.2 / 0.2 / 0.1 of diet items |
| | Expert annotation of targets | $b + N(0, \sigma_{KB}^2)$, rounded to 0.25; $\sigma_{KB} = 0.15$ |
| | Rule weights $w_f$ (HTN, HCHOL, OVERW, SMOK, DIAB, LOWPA) | 1.0, 0.8, 0.7, 1.0, 0.9, 0.7 |
| Behaviour | History length | $\min(40, 5 + \text{Poisson}(15))$ |
| | Choice logit | $1.5\,a_{ui} + \beta B_{ui} + \ln 0.6 \cdot [\text{contraindicated}]$, $\beta = 1$ |
| | Rating | $\text{clip}(\text{round}(3 + a_{ui} + B_{ui} + \varepsilon), 1, 5)$, $\varepsilon \sim N(0, 0.7^2)$ |
| BPR-LTR | Features / parameters | $x_u \otimes x_i$ (11 × 21) and $p_u \otimes c_i$ (4 × 4); 247 |
| | Optimiser | Adam, learning rate $0.05 \times 0.95^{\text{epoch}}$, 40 epochs, batch 512, $\lambda = 10^{-3}$ |
| MF-RP | Model | Biased MF, $k = 8$, SGD, learning rate 0.01, 30 epochs, $\lambda = 0.05$; ridge fold-in ($\lambda = 1$) |
| Hybrid | Search grid | $\alpha_{\min} \in \{0, 0.1, \ldots, 0.6, 0.8\}$, $n_0 \in \{0, 1, 2, 5, 10\}$; selected $\alpha = 0.5$, $n_0 = 0$ in all seeds |
| Relaxation | Session requirements | R1 always; R2–R4 each with probability 0.7, random importance order |
| Evaluation | Seeds; list length | 5 (sensitivity analyses: 3); $N = 5$ |
| | History lengths (cold start) | $h \in \{0, 1, 2, 5, 10, 20\}$ |